\documentclass[referee,pdflatex,sn-nature]{sn-jnl} 
\usepackage{graphicx}%
\usepackage{multirow}%
\usepackage{amsmath,amssymb,amsfonts}%
\usepackage{amsthm}%
\usepackage{mathrsfs}%
\usepackage[title]{appendix}%
\usepackage{xcolor}%
\usepackage{textcomp}%
\usepackage{manyfoot}%
\usepackage{booktabs}%
\usepackage{algorithm}%
\usepackage{algorithmicx}%
\usepackage{algpseudocode}%
\usepackage{listings}%
\usepackage{lineno}

\theoremstyle{thmstyleone}%

\theoremstyle{thmstyletwo}%

\theoremstyle{thmstylethree}%

\begin{document}

\title[Article Title]{No recent long-lived habitable states on Venus due to spin-climate interaction}

\author*[1,2]{\fnm{Andrea M.} \sur{Salazar}}
\email{amjsalaza@mit.edu}

\author[1,3]{\fnm{Robin} \sur{Wordsworth}}

\affil[1]{
\orgdiv{Department of Earth and Planetary Sciences},
\orgname{Harvard University},
\orgaddress{
\street{20 Oxford St},
\city{Cambridge},
\state{Massachusetts},
\postcode{02138},
\country{USA}
}}

\affil[3]{
\orgdiv{School of Engineering and Applied Sciences},
\orgname{Harvard University},
\orgaddress{
\street{20 Oxford St},
\city{Cambridge},
\state{Massachusetts},
\postcode{02138},
\country{USA}
}}

\affil[2]{
\orgdiv{Present address: Department of Earth, Atmospheric and Planetary Sciences},
\orgname{Massachusetts Institute of Technology},
\orgaddress{
\street{21 Ames St},
\city{Cambridge},
\state{Massachusetts},
\postcode{02142},
\country{USA}
}}

\abstract{Venus could have been habitable with surface liquid water for up to four billion years if it always had a slow rotation that promoted strong cloud cover. However, atmospheric evolution can affect spin through the atmospheric thermal tide, and past habitable periods could therefore drive Venus into a spin state different from that observed today. This coupling between climate and rotation rate has not been considered in previous studies of Venus's habitability history. Here we show using a coupled atmospheric tide and spin evolution model that the strong atmospheric thermal tide generated by a habitable atmosphere pushes the planet into a rapidly rotating regime with weak cloud cover, inducing a runaway greenhouse. In the model, the duration of the habitable state decreases the later it begins, as a brighter Sun requires progressively slower rotation to maintain habitability. The maximum duration is 300 million years if Venus's initial rotation rate was slow and habitability started soon after formation. 
Only planets with initial rotation periods longer than 4 days reached a modern Venus spin state within the age of the Solar System, suggesting a giant impact slowed Venus's rotation during formation.
Our results suggest that if Venus had a habitable state, it was early in its history and short-lived. They also imply that Venus-like exoplanets around Sun-like stars are unlikely to be observed in a habitable state.}

\maketitle

\section{Introduction}\label{sec1}

Understanding the climate divergence between Venus and Earth is fundamental to our concept of planetary habitability\cite{kane2024venus}, but Venus's climate evolution is largely a mystery \cite{gillmann2022long}. Despite its hellish surface today, Venus may have been habitable for billions of years in the past if it once had a more Earth-like atmosphere and a slow rotation rate conducive to the formation of strong substellar cloud cover\cite{yang2013stabilizing, way2016venus,Way2020} to protect it from a runaway greenhouse.

The surface of Venus is relatively young (approximately 0.5 Gyr on average\cite{phillips1992impact,strom1994global, kreslavsky2015resurfacing}), potentially due to a mass resurfacing event that either episodically or catastrophically deposited volcanic plains, obscuring more ancient records. The highland tesserae may be older than the average surface (up to 1.5 Gyr\cite{ivanov1993density,gilmore1997duration}), and are of particular interest to upcoming missions\cite{garvin2022revealing, bruzzone2020envision} searching for evidence of water-rock interactions or tectonic recycling that would suggest a relatively recent history of surface liquid water.  

Venus's current spin state is extremely slow (with a 243 day period\cite{campbell2019mean}, slower than the orbital period of 225 days) and retrograde (with a planetary obliquity close to 180$^\circ$). This slow--but not tidally locked--spin state is theorized to be an equilibrium determined by two opposing tidal torques\cite{ingersoll1978venus, correia2001four}: the gravitational tide which slows a planet's rotation\cite{kaula1964tidal,barnes2017tidal} and the atmospheric thermal tide which speeds up a planet's rotation\cite{dobrovolskis1980atmospheric,leconte2015asynchronous,auclair2017rotation} (Figure 1a). Venus's current atmospheric thermal tide is strong enough to prevent tidal locking, but still weak enough to allow very slow rotation. Though Venus hosts a massive 92-bar atmosphere, the high atmospheric opacity and strong absorption near the cloud-tops limits sunlight from reaching the surface and weakens the atmospheric thermal tide\cite{ingersoll1978venus, dobrovolskis1980atmospheric}. In contrast, an Earth-like atmosphere could host a thermal tide nearly an order of magnitude stronger\cite{leconte2015asynchronous}, leading to a drastically different rotation rate\cite{salazar2024feasibility}. 
All previous studies of Venus's evolution have assumed either a fixed atmospheric state\cite{lago1979possible,correia2001four, revol2023spin} or a fixed, slow rotation\cite{way2016venus, Way2020}, but the spin and climate on Venus are tightly coupled through the atmospheric thermal tide, a connection that has not been rigorously studied in any previous investigation of Venus's habitability history. We present here a novel spin-climate model to constrain the duration of a past habitable period on Venus.

\section{Results}

\subsection{Spin-Climate  Model}
We model Venus's rotation and obliquity evolution by considering torques from three dissipative effects\cite{correia2001four}: the gravitational tide with Andrade rheology\cite{efroimsky2013tidal, walterova2023andrade}, core-mantle friction (CMF) \cite{aoki1969friction,correia2006core}, and the atmospheric thermal tide\cite{dobrovolskis1980atmospheric,auclair2018atmospheric,leconte2015asynchronous,salazar2024feasibility} (Methods). Direct climate simulations over 4.6 Gyr of evolution are not computationally feasible, so we developed a novel parametrized approach based on general circulation model (GCM) studies that permits a comprehensive investigation across a wide parameter space. The atmospheric thermal tide depends on forcing frequency, $\sigma = m\Omega - ln$, a linear combination of order $m$ and $l$ of the difference between the rotation, $\Omega$, and orbital mean motion of the planet, $n$ \cite{leconte2015asynchronous, auclair2019generic}. We model the dependence of the thermal tide on the climate state with a parametrized model developed from a suite of GCM experiments\cite {salazar2024feasibility} (Methods). 

Venus's atmosphere transitions through three states in our model: an early steam atmosphere, a habitable atmosphere, and a modern Venus atmospheric state (Figure 1b).  We perform $50,000$ Monte-Carlo simulations with uniform sampling of initial obliquity, $\epsilon_o$, between 0 and 180$^\circ$, and initial rotation rate, $\Omega_o$ between 1 and 400-day periods\cite{miguel2010planet}. As the goal of this work is to investigate whether a long-lived habitable state is self-consistent, the steam and modern Venus atmospheric states are modeled simplistically (Methods). To set an upper limit on the duration of a past habitable period on Venus, we take the conservative approach of manually terminating the steam state, thus giving all solutions the opportunity to be habitable. To account for uncertainty in the duration of the steam atmosphere state, $\Delta t_s$, we randomly vary the prescribed $\Delta t_s$ between 1 Myr\cite{hamano2013emergence} and 4 Gyr\cite{turbet2021day} (Table \ref{tab:parameter_ranges}), after which, the planet may enter a habitable state. In the habitable state, large temperature gradients between the day and night side of slow-rotating planets drive a large-scale circulation (Figure 1b), which promotes extensive dayside cloud cover, protecting Venus from a runaway greenhouse. We include a parameterization of planetary albedo due to cloud cover in the habitable state as a function of rotation rate and insolation based on GCM results \cite{yang2013stabilizing, yang2014strong, way2016venus}. The habitable state persists as long as the absorbed shortwave radiation (ASR) is below the runaway greenhouse threshold\cite{kasting1993habitable, kopparapu2013habitable, goldblatt2013low}, $S^{RG}$. We also impose a mass resurfacing event at $t_r = 4$ Gyr, which transitions the planet to a modern Venus atmosphere even if ASR $< S^{RG}$. Thus, all planets end with a modern Venus atmosphere, but not all planets end with a spin state consistent with Venus today. 

Differences in initial spin state and duration of the steam atmosphere state lead to four possible final spin states (Figure 1c and Figure 2): i) tidally locked (gray dots), with $\Omega = n$, ii) prograde equilibrium spin (blue dots), where the planet ends in the prograde 77 day equilibrium of the balance between the modern Venus's atmospheric thermal and gravitational tide\cite{correia2001four}, iii)  observed Venus spin (orange dots), with a retrograde rotation period consistent with the observed 243 days, or iv) not equilibrated (green dots), where the planet did not reach one of the three equilibria within the 4.6 Gyr integration.   
\subsection{Short-lived habitable states due to spin-out via the thermal tide}

From here, we focus on the durations of the habitable states of the solutions that end with an observed Venus spin state, as these are the only simulations consistent with today.
At the end of the steam atmosphere state, if the rotation rate is above the critical rotation rate required for strong cloud cover, $\Omega_{RG}(t)$ (which ranges from 16 days to over 200 days in time due to solar evolution, Methods), Venus experiences no habitable period. This occurs in 4/5 of our simulations for planets that begin with rotation periods shorter than about 11 days (Figure 2, red-outlined orange dots). If at the end of the steam state, the rotation rate is slow enough to form strong cloud cover ($\Omega$ $<$ $\Omega_{RG}$), Venus enters a habitable state. In the habitable state, the atmospheric thermal tide is strong and dominates the contributions from the gravitational tide and core-mantle friction (Figure 3). Thus, the rotation rate of Venus increases until eventually it is rotating too rapidly to maintain substellar cloud cover and enters a runaway greenhouse. This ``spin-out'' of the habitable state via the thermal tide occurs rapidly, with an average habitable duration, $\Delta t_\mathrm{hab}$, of 130 Myr and a maximum of 290 Myr. The ``spin-out'' mechanism occurs for \textit{all} solutions that end with an asynchronous rotation (tidally locked solutions are protected by their stable equilibrium) and is independent of the assumption that Venus's current spin is an equilibrium. In fact, spin-out will occur on any planet where the atmospheric thermal tide in the habitable state pushes the planet toward a rotation rate that is \textit{faster} than the critical rotation rate ($\Omega_{eq, hab} > \Omega_{RG}$). 

The duration of the habitable period is determined by the spin-out timescale: the time required for the atmospheric thermal tide to spin the planet up to its critical rotation rate, $\Omega_{RG}(t)$. It depends on the strength of the atmospheric thermal tide, solar luminosity (and, therefore, time), and the rotation rate at the end of the steam period/beginning of the habitable period. This is roughly equal to the initial rotation rate for short-lived steam states. By integrating the torque due to the thermal tide between the initial frequency, $\sigma_o = \Omega_o - n$, and the frequency at which the planet undergoes a runaway greenhouse, $\sigma_{RG}(t) = \Omega_{RG}(t)-n$ (Methods), we obtain a simple formula for the duration of the habitable state (Equation S19),
\begin{equation}\label{eq:delta_t_hab}
    \Delta t_\mathrm{hab} = \frac{C\omega_o}{K_a q_o}\left[\ln(\sigma_{RG}(t)/\sigma_{o}) + \frac{1}{2\omega_o^2}(\sigma_{RG}(t)^2-\sigma_o^2)\right],
\end{equation}
where $C$ is the principal moment of inertia of the planet, $K_a$ is the thermal tide torque constant (Methods), $q_o$ is the magnitude of the pressure anomaly that drives the thermal tide at zero frequency, and $\omega_o$ is the thermal equilibration timescale for the planet. The stronger the atmospheric thermal tide (larger $q_o$), the shorter the habitable period becomes. Additionally, the habitable state is longer for planets with slow initial rotation periods (small $|\sigma_o|$) because more time is required for the thermal tide to spin the planet up to its critical rotation rate (Figure 4a).

In all cases, the habitable state terminates due to the increase in rotation rate (and subsequent decrease in cloud cover) via the strong atmospheric thermal tide of the habitable atmosphere. This result holds for any reasonable assumed habitable atmosphere composition, from a thin 0.5 bar N$_2$ state to a 10 bar CO$_2$ dominated state. In the baseline simulations, $q_o = 1710$ Pa and $\omega_o = 1.5\times10^{-6}$ s$^{-1}$. For $\Omega^{RG}$ near 16 days (Figure 3), the approximate scaling reproduces the dependence of the duration of the habitable period on the initial rotation period (Figure 4a, dotted black line). To achieve the maximum habitable period duration of about 300 million years, Venus requires a slow initial rotation period (less than 32 days). Such a slow starting rotation would have implications for Venus's formation, as we discuss below.

\subsection{Shortening of habitable period at later times}

More recent habitable states are significantly shorter-lived than ancient habitable states (Figure 4b). Early habitable states occur when the steam atmosphere state is brief, so the last habitable time is set by the duration of the habitable state (1:1 black line in Figure 4b). The duration of the habitable period decreases sharply for more recent periods. As the Sun brightens, Venus requires a progressively slower rotation rate (stronger cloud cover) to remain habitable. In the red-shaded region in Figure 3, the retrograde rotation threshold for habitability increases from a 16-day period at the beginning of the Solar System to over 200 days by the present day. The spin-out timescale in Equation \eqref{eq:delta_t_hab} is determined by the time required to spin the planet up from its initial rotation period to the critical rotation period. A slower critical rotation decreases the spin-out time, leading to briefer habitable states under a brighter Sun.  

The duration of the habitable state for more recent habitable periods should be considered an optimistic upper limit. Because habitable periods are brief due to the spin-out of the thermal tide, only planets with long-lived steam atmosphere states pass into a habitable period late in Venus's history. However, long-lived steam states would result in very little water. We take a conservative approach in this model by enforcing the end of the steam state and assuming it can be followed by a habitable state. 

\subsection{Additional insights into Venus's formation and evolution}

Though only the solutions that end with the spin state observed on modern Venus are consistent with today, insights into Venus's formation and evolution can still be gleaned by analyzing the trajectories of the other final spin states. For example, all planets with initial rotation periods shorter than 4 days cannot spin down to the observed Venus spin state within the age of the Solar System and are not equilibrated (Figure 2). Planet formation models predict rapid prograde primordial rotation rates in the absence of giant impacts\cite{schlichting2007effect,takaoka2023spin,visser2020spinning} consistent with observed rotation periods of rocky Solar System bodies without strong tidal effects (between 5 and 25 hours\cite{russell2012dawn, konopliv2018ceres,cuk2012making, vernazza2020basin}, vertical lines in Figure 4a). Therefore, our results suggest that Venus must have experienced either a giant impact that slowed its rotation rate or significantly enhanced tidal dissipation in its early history, potentially via a hotter interior \cite{musseau2024viscosity} or the presence of a primordial magma ocean\cite{farhat2025tides}. Due to their rapid initial rotations, none of the nonequilibrated solutions experience habitable periods. 

Additionally, long-lived steam states tend to result in tidally locked solutions due to the weak thermal tide, especially for planets with slow initial rotation rates (Figure 2). The steam state on Venus may have lasted much longer than on Earth due to its higher insolation\cite{turbet2021day}, with a lifetime determined by rates of water loss\cite{hamano2013emergence}. Our model suggests that, especially for a slow initial rotation rate, a long-lived steam atmosphere state tends to result in tidal locking, which is not consistent with Venus's present-day rotation. 

\begin{figure}
    \centering\includegraphics[width=1\linewidth]{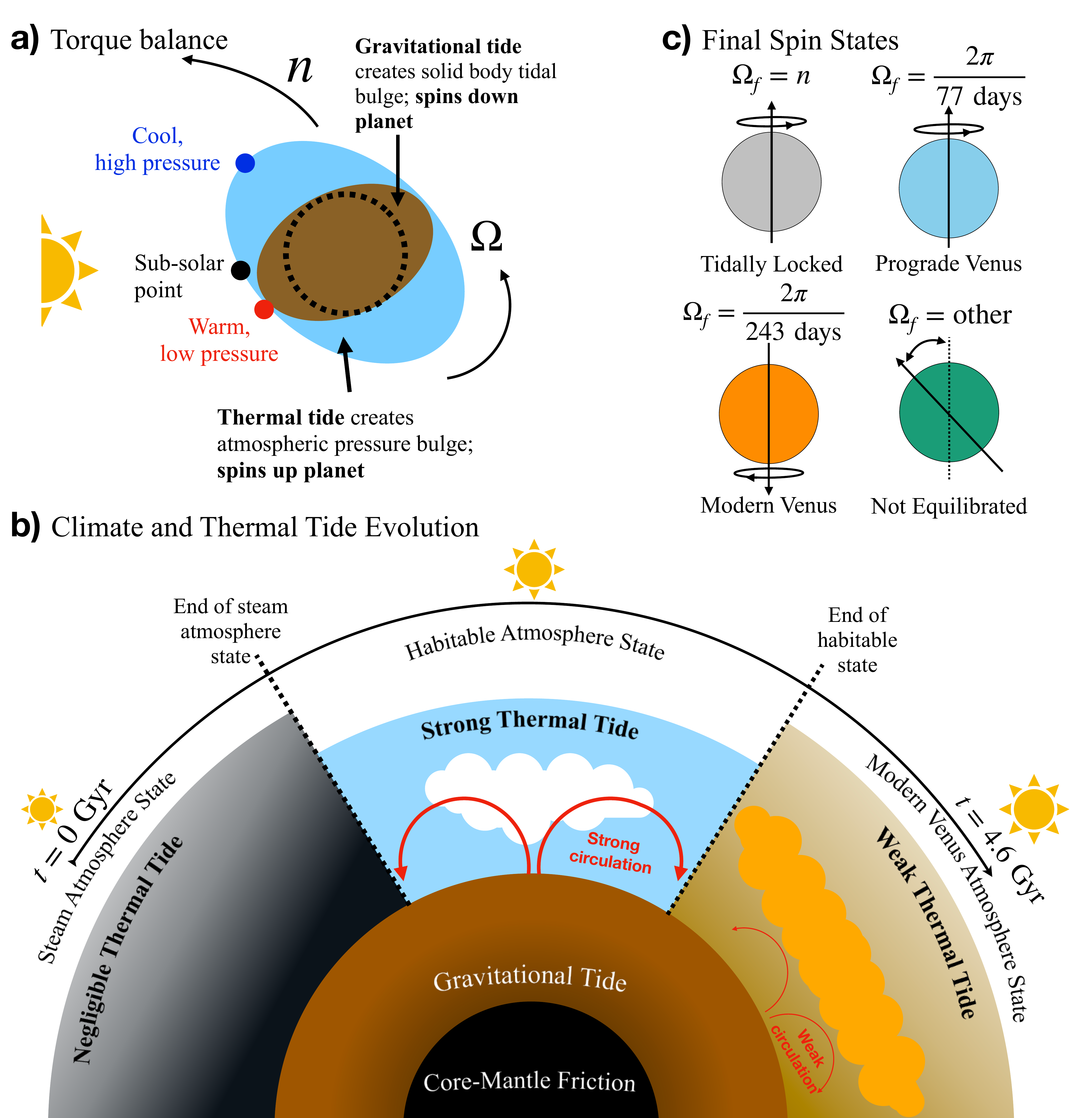}
    \caption{\textbf{Coupled spin-climate evolution model.} a) Tidal bulges created from the thermal tide (blue ellipse) and the gravitational tide (brown ellipse). Thermal inertia in the atmosphere creates a lag between the orientation of pressure bulge and the planet-star axis. Energy dissipation in the planet's interior creates a lag between the solid body bulge and the planet-star axis. The gravity of the star provides opposing torques on each bulge. b) Atmospheric evolution of Venus. Planet begins in a steam atmosphere stage with high atmospheric opacity and a negligible thermal tide. In the habitable state, the thermal tide is strong, driven by strong day-night side circulation driven by surface heating. In the modern Venus atmospheric state, the thermal tide is weak due to high atmospheric opacity. c) Final spin states at the end of 4.6 Gyr integration.}
    \label{fig:VenusSCEM}
\end{figure}

\begin{figure}[ht]
\centering
\includegraphics[width=\linewidth]{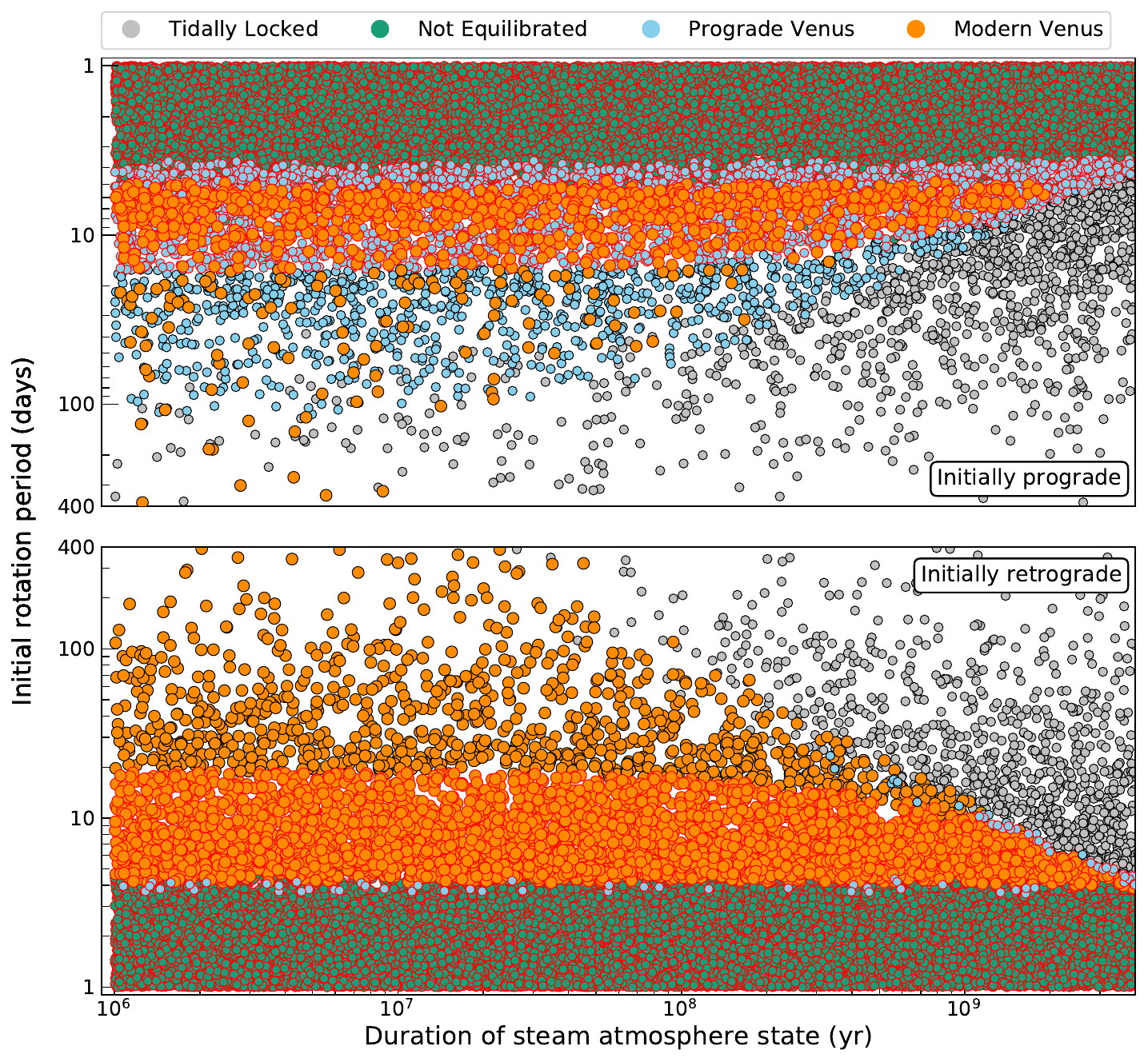}
\caption{\textbf{Dependence of final spin state on initial spin state and duration of steam atmosphere state.} The top panel shows solutions that began with obliquity less than 90$^\circ$ (prograde) and the bottom panel shows solutions that began with obliquity higher than 90$^\circ$ (retrograde). Red circled dots were never habitable due to their rapid initial rotation rate. Orange dots represent solutions that end in the same spin state observed on modern Venus, enlarged for emphasis.}
\label{fig:pathways}
\end{figure}

\begin{figure}
    \centering
    \includegraphics[width=1\linewidth]{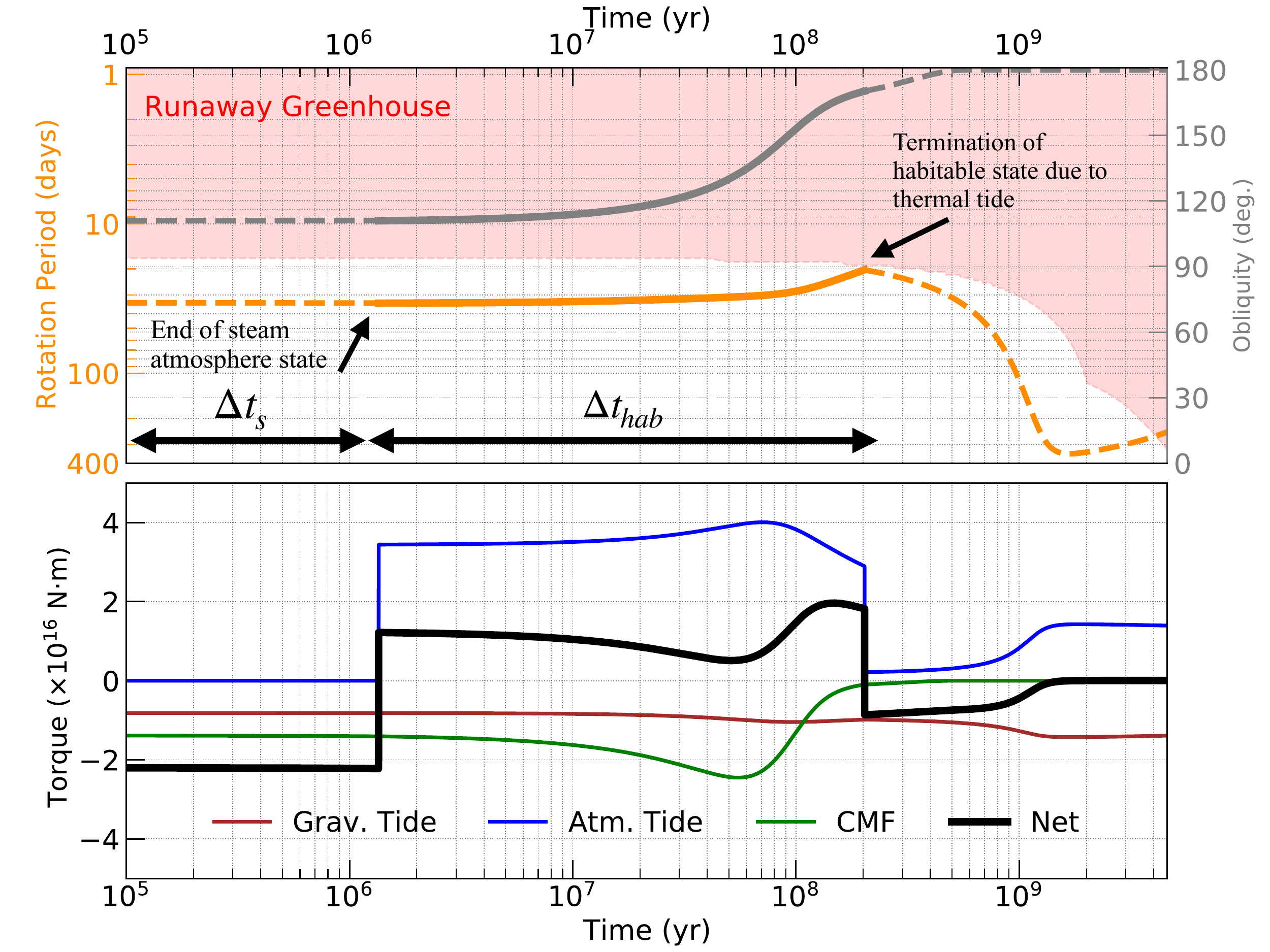}
    \caption{\textbf{Spin-out of habitable state via the atmospheric thermal tide.} Top panel shows the evolution of spin (orange line) and obliquity (gray line) for one modern Venus planet. The red Runaway Greenhouse region is defined as the region where ASR $>$ $S^{RG}$ due to the rapid spin rate and weak cloud cover. The bottom plot shows the contribution to the net torque (black line) of the gravitational tide (brown line), the atmospheric thermal tide (blue line) and core-mantle friction (green line). In the habitable state, the atmosphere thermal tide dominates the net torque, pushing the planet into a rapidly rotating regime and terminating the habitable state.}
    \label{fig:spinout}
\end{figure}

\begin{figure}
    \centering
    \includegraphics[width=0.8\linewidth]{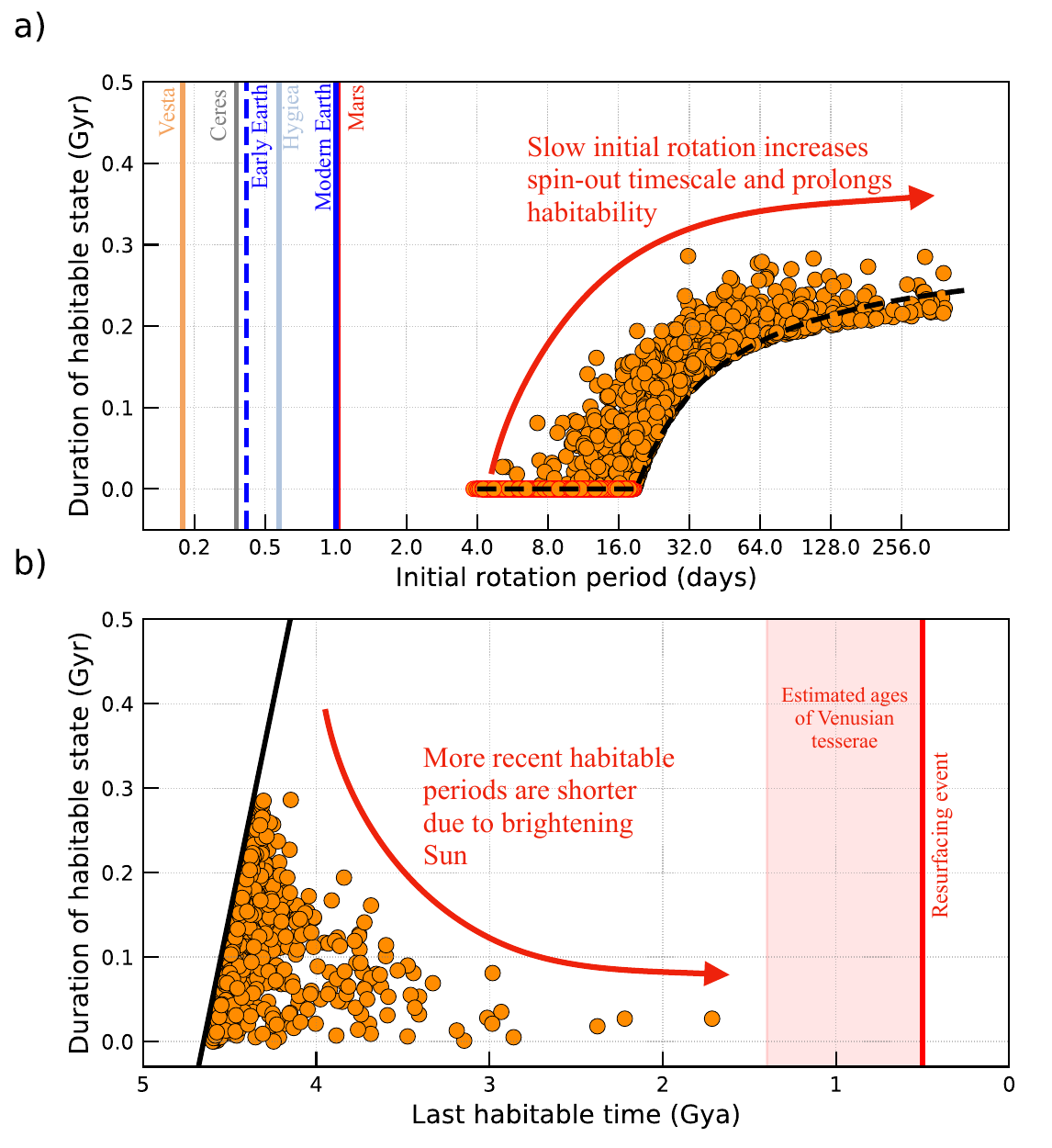}
    \caption{\textbf{Short-lived habitable periods on Venus.} a) Slow initial rotation prolongs habitable state by increasing spin-out timescale. The prediction from Equation~\eqref{eq:delta_t_hab} is shown with the dashed black line. For reference, the rotation rates of non-tidally evolved rocky bodies in the Solar System are indicated by vertical lines. b) More recent habitable states are very brief due to solar evolution. Habitable periods that may be recorded in the oldest tesserae are shorter than 50 million years. The black solid line is 1:1.}
    \label{fig:length_hab}
\end{figure}

\section{Discussion}

We find that i) habitable periods on Venus are short-lived due to spin-out via the thermal tide, ii)  the duration of the habitable period increases with slower initial rotation, and iii) more recent habitable periods are shorter than more ancient periods. Sensitivity studies show that these three core results are robust to modelling assumptions regarding the strength of CMF, the magnitude of tidal dissipation in the interior, the surface pressure in the habitable state, the runaway greenhouse limit, the strength of the thermal tide in the steam state, the assumption that Venus's current spin is in equilibrium, and the albedo parameterization (Table S1). The above conclusions rely only on two physical mechanisms: i) that the equilibrium rotation rate between the gravitational tide and thermal tide of the habitable atmosphere is \textit{faster} than the critical rotation rate for habitability, and ii) that the Sun brightens in time, requiring a slower rotation rate for habitability. 

Our results have important implications for planned missions to Venus\cite{garvin2022revealing, bruzzone2020envision,smrekar2022veritas} and future missions to characterize the atmospheres of Venus-like exoplanets\cite{quanz2022large, feinberg2024habitable}. We find a maximum possible Venusian habitable period of 300 million years. However, this period would have ended 4 Gya, and thus, any evidence is likely covered by the relatively young surface observed on Venus today. The highland tesserae on Venus are possibly the oldest terrain, with approximate maximum ages of 1.5 Gyr\cite{basilevsky1994global}, and have been proposed as remnants of ancient continents. Only a few solutions from this model have habitable periods that approach the age of the tesserae, and they require extremely late onsets of habitability when water is likely to have already been lost, suggesting that evidence of water-rock interactions is unlikely to be found. Additionally, the ancient habitable atmospheres that this model predicts may not have been stable against escape early in the Solar System's history due to high solar XUV flux\cite{johnstone2021young}, meaning our results should be viewed as an optimistic upper limit. 

Our model also provides insights into Venus's formation history. No planet with an initial rotation period shorter than 4 days spun down to a modern Venus spin state within the age of the Solar System in our model. Planet formation models predict that primordial rotation rates of rocky bodies should be very rapid and prograde \cite{schlichting2007effect, takaoka2023spin}, consistent with the observed spin-rate of non-tidally evolved bodies in the Solar System. Without enhanced tidal dissipation earlier in Venus's history, either from a hotter mantle\cite{musseau2024viscosity} or a prolonged magma ocean state\cite{farhat2025tides}, this model suggests that a giant impact is necessary to slow the planet's initial rotation rate to less than 4 days. Many impact scenarios could be consistent with Venus's current rotation rate, and the impact's geometry and size would strongly affect the post-impact thermal state of the interior\cite{bussmann2025possibility}.  Enhanced dissipation in water oceans cannot provide additional slow-down, as peak dissipation tends to occur in rapidly rotating regimes\cite{green2019consequences}, which are inconsistent with habitability and surface water oceans due to weak cloud cover. 

Additionally, our model predicts that spin-out occurs for any planet where the thermal tide pushes the planet into a rapidly rotating regime. Around Sun-like stars, we expect very brief, if any, habitable states, and therefore, it may be unlikely to observe a Venus-like planet in a habitable state around Sun-like stars. Venus-like planets around smaller stars may prove to be better targets due to the strong dependence of the gravitational tide on orbital semi-major axis ($\propto a^{-6}$). Given the recent non-detections of atmospheres on rocky planets around M-stars\cite{zieba2023no}, Venus-like planets may have the best chances for long-term habitability around K-stars. 

\section{Methods}

\subsection{Spin-Obliquity Evolution Model}

The spin evolution model solves the time evolution of $L$ and $\epsilon$. $L = C\Omega$ is the angular momentum of the planet with rotation rate $\Omega$ projected onto the principal axis with moment of inertia $C$. The obliquity of the planet is $\epsilon$. The full spin-obliquity evolution is derived considering three dissipative effects: the gravitational tide, core-mantle friction, and the atmospheric thermal tide\cite{kaula1964tidal, dobrovolskis1980atmospheric}, 
\begin{align}
    C\frac{d\Omega}{dt} &= -K_g\sum_\sigma b_g(\sigma)\Lambda_\sigma(\cos\epsilon) - K_a\sum_\sigma b_a(\sigma)\Lambda_\sigma(\cos\epsilon) - \Omega K_f\cos^2\epsilon\sin^2\epsilon \\
    \frac{d\epsilon}{dt} &= -\frac{K_g}{C}\frac{\sin\epsilon}{\Omega}\sum_\sigma b_g(\sigma)\Theta(\cos\epsilon) - \frac{K_a}{C}\frac{\sin\epsilon}{\Omega}\sum_\sigma b_a(\sigma)\Theta(\cos\epsilon) - K_f\cos^3\epsilon\sin\epsilon.
\end{align}
where the first term in each equation represents the torque by the gravitational tide, the second term is the atmospheric thermal tide, and the third term is the contribution from core-mantle friction. The frequency-dependent dissipation effects for the gravitational and atmospheric thermal tides are given by $b_g(\sigma)$ and $b_a(\sigma)$, respectively. The torque constants, $K_\tau$ are defined for each component below. Due to the non-circular aspect of the orbit, $\sigma$ represents linear combinations of $\Omega$ and $n$. The series $\Lambda_\sigma(\cos\epsilon)$ and $\Theta(\cos\epsilon)$ are polynomials of $\cos\epsilon$\cite{ingersoll1978venus,correia2003different}. We restrict our analysis to small orbital eccentricity, which allows us to truncate the series,
\begin{align}
    \sum_\sigma b_\tau(\sigma)\Lambda_\sigma(\cos\epsilon) &= b_\tau(\Omega)\frac{3}{4}\cos^2\epsilon(1-\cos^2\epsilon) \\
    & + b_\tau(\Omega-2n)\frac{3}{16}(1+\cos\epsilon)^2(1-\cos^2\epsilon) \nonumber\\
    & + b_\tau(\Omega+2n)\frac{3}{16}(1-\cos\epsilon)^2(1-\cos^2\epsilon) \nonumber\\
    & + b_\tau(2\Omega)\frac{3}{8}(1-\cos^2\epsilon)^2 \nonumber\\
    & + b_\tau(2\Omega-2n)\frac{3}{32}(1+\cos\epsilon)^4 \nonumber\\
    & + b_\tau(2\Omega+2n)\frac{3}{32}(1-\cos\epsilon)^4 \nonumber,
\end{align}
and,
\begin{align}
    \sum_\sigma b_\tau(\sigma)\Theta_\sigma(\cos\epsilon) &= b_\tau(2n)\frac{9}{16}\sin^2\epsilon \\
    & + b_\tau(\Omega)\frac{3}{4}\cos^3\epsilon \nonumber\\
    & + b_\tau(\Omega-2n)\frac{3}{16}(1+\cos\epsilon)^2(2-\cos\epsilon) \nonumber\\
    & + b_\tau(\Omega+2n)\frac{3}{16}(1+\cos\epsilon)^2(2+\cos\epsilon) \nonumber\\
    & + b_\tau(2\Omega)\frac{3}{8}\sin^2\epsilon\cos\epsilon \nonumber\\
    & + b_\tau(2\Omega-2n)\frac{3}{32}(1+\cos\epsilon)^3 \nonumber\\
    & + b_\tau(2\Omega+2n)\frac{3}{32}(1-\cos\epsilon)^3 \nonumber,
\end{align}
where $\tau$ indicates either $g$ or $a$. Neglecting order $e^2$ terms is a good approximation for modern Venus \cite{correia2003long}, but higher eccentricity states may have occurred, especially early in its history \cite{kane2020could}. Higher eccentricity introduces additional tidal harmonics that can lead to capture in spin-orbit resonances and therefore alter the detailed spin evolution \cite{revol2023spin}. However, because the focus of this work is on the evolution of the habitable state and the behavior of the cloud feedback in high eccentricity states is unconstrained, we restrict our analysis to low eccentricity. 

\subsubsection{The Gravitational Tide}

The gravitational tide arises due to the gradient of the gravitational force from the star across a planet's surface (i.e., the side of the planet facing the star experiences slightly stronger gravitational attraction than the side facing away). This leads to a deformation of the planet's solid body into a tidal bulge. Dissipation of energy in either the interior of the planet or the oceans on the surface induces a lag between the orientation of the tidal bulge and the planet-star axis. The quadrupole moment ($l=2$ component of the spherical harmonic expansion of the shape of the tidal bulge) is therefore asymmetric and misaligned with the planet-star axis. The gravity of the star provides a torque on the tidal bulge which tends to push the planet toward a synchronous rotation ($\Omega=n$). 

The torque constant for the gravitational tide is  \cite{murray1999solar, correia2003different}
\begin{equation}
    K_g = \frac{GM_*^2R^5}{a^6},
\end{equation}
where $G$ in the gravitational constant, $M_*$ is the mass of the Sun, $R$ is the radius of Venus, and $a$ is the semi-major axis of Venus's orbit around the Sun (assumed constant at its present-day value). 

The frequency-dependent dissipation, $b_g(\sigma)$, depends on the specific rheology of the planet's interior or on tidal dissipation in the planet's ocean. Historically, previous studies have taken simplifying approaches by either assuming that the tidal phase lag was independent of frequency (the constant phase lag or Constant-$Q$ model) or by assuming the phase lag was linearly proportional to forcing frequency (the constant time lag or the viscous model). Both approaches are highly simplistic and contain contradictions in their formulation \cite{efroimsky2009tidal}. Therefore, in this work we adopt the Andrade rheological model to describe tidal dissipation. At low forcing frequencies, the body's response is mostly viscous. However, at higher frequencies, the body's response is elastic. The Andrade rheological model captures the viscoelastic response of bodies: that is, it accounts for both the short and long timescales of response \cite{efroimsky2013tidal}. In the Andrade rheology \cite{Valente2023}, 
\begin{equation}
    b_g(\sigma)_\mathrm{Andrade} = (k_f - k_e)\frac{B(\sigma)\sigma\tau}{A(\sigma)^2 + B(\sigma)^2},
\end{equation}
where,
\begin{align*}
    A(\sigma) &= \sigma\tau\left[1 + |\sigma\tau|^{-\beta}\left(\frac{\tau_e}{\tau}\right)^{1-\beta}\cos\left(\beta\pi/2\right)\Gamma(1+\beta)\right] \\
    B(\sigma) &= 1 + |\sigma\tau|^{-\beta}\left(\frac{\tau_e}{\tau}\right)^{1-\beta}\sin\left(\beta\pi/2\right)\Gamma(1+\beta).
\end{align*}

Here, $\tau_e$ is the elastic relaxation timescale (about 500 years for Earth), $k_f$ is the fluid Love number, and $k_e$ is the elastic Love number. The total relaxation time is $\tau = k_f\tau_e/k_e$. The Andrade scaling coefficient, $\beta$, is between 0.2--0.3. 

On Earth, the ocean is the dominant source of tidal dissipation (responsible for about 2.8 TW compared to 0.08 TW in the solid body)\cite{ray1996detection, egbert2001estimates}. Ocean dissipation is therefore the dominant driver of lunar recession and length-of-day changes on Earth. However, rotation rate and continental configuration are of first-order importance for the strength of ocean tidal dissipation (and, therefore, its contribution to the gravitational tide). Studies of the hypothetical dissipation in a Venusian ocean showed that dissipation only reaches Earth-like values for rapid rotation periods (around 8 days) due to resonance with ocean basins\cite{green2019consequences}. Slower rotation rates had dissipation a factor of one-tenth or less. Converting these dissipation rates to an approximate tidal quality factor (Supplementary Figure 1) shows that the effects of the ocean are small compared to the solid tide for slow rotation periods. As rapid rotation periods are inconsistent with surface oceans, we ignore the effects of ocean tides in this model.

\subsubsection{Core Mantle Friction}

Our model incorporates viscous friction at the core-mantle boundary. Due to compositional differences, the rotation of the planet produces slightly different ellipticity between the core and the mantle. This leads to differences in precession rates, which creates friction at the boundary. The torque constant for core-mantle friction is given by\cite{correia2003different},
\begin{equation}
    K_f = \frac{\kappa}{\gamma_{el}}\left(\frac{n}{\Omega}\right)^4\left(\frac{3E_d}{2E_c}\right)^2,
\end{equation}
where $\kappa$ is the effective friction coupling constant, $E_d$ is the dynamical ellipticity of the planet, $E_c$ is the dynamical ellipticity of the core, and $\gamma_{el}$ is a mantle elastic deformation factor\cite{correia2003long} equal to 0.75. We assume viscous friction at the core-mantle boundary such that,
\begin{equation}
    \kappa = 2.62C_c|\Omega|\sqrt{\zeta_e},
\end{equation}
where $C_c$ is the principal moment of inertia of the core and $\zeta_e$ is the Ekman number of the core,
\begin{equation}
    \zeta_e = \frac{\nu}{|\Omega|R_c^2}.
\end{equation}
The radius of the core is $R_c$, and $\nu$ is the effective kinematic viscosity of the core. This value is highly uncertain and spans many orders of magnitude. Here we choose $\nu = 1\times10^{-2}$ m$^2$s$^{-1}$ as done in previous studies \cite{correia2001four} but explore a lower limit of $\nu = 10^{-4}$ (weak core-mantle friction) and an upper limit of $\nu=10$ m$^2$s$^{-1}$ (strong core-mantle friction).  The distribution of final states varies between these three cases, but the duration of the habitable period is insensitive to the strength of core-mantle friction (Supplementary Table 1). 

\subsubsection{The Atmospheric Thermal Tide}

The atmospheric thermal tide arises due to differential heating of a planet's atmosphere over the course of a diurnal cycle. Temperature gradients induce large scale mass redistribution such that warm regions have negative pressure anomalies and cold regions have positive pressure anomalies, creating a pressure bulge. The thermal inertia of the planet's atmosphere leads to a phase lag between the hottest part of the atmosphere and the substellar point, thus the pressure bulge is not aligned with the planet-star axis and the gravity of the star provides a torque on the bulge which is communicated to the solid body via boundary layer friction\cite{correia2003different,auclair2018atmospheric, farhat2024thermal}. 

The torque coefficient of the atmospheric thermal tide is given by\cite{ingersoll1978venus, correia2003long,correia2003different},
\begin{equation}
    K_a = \frac{3M_*R^3}{5\rho a^3},
\end{equation}
where $\rho$ is the average density of the planet. The frequency dependence of the thermal tide can be well approximated using a model of a periodically heated thermal slab\cite{leconte2015asynchronous, salazar2024feasibility},
\begin{equation}\label{eq:ba_sig}
    b_a(\sigma) = q_o\frac{\sigma/\omega_o}{1+(\sigma/\omega_o)^2}.
\end{equation}
The magnitude of the pressure quadrupole at zero frequency (tidally locked), $q_o$, depends on atmospheric properties such as surface pressure\cite{leconte2015asynchronous}, $p_s$, longwave, $\tau_\mathrm{LW}$, and shortwave, $\tau_\mathrm{SW}$, opacity, planetary albedo, $\alpha$, and incident shortwave radiation, $S$ \cite{salazar2024feasibility}. An approximate analytic expression for $q_o$ that reproduces results of general circulation model (GCM) results\cite{salazar2024feasibility},
\begin{equation}
    q_o = \frac{1}{4}\sqrt{\frac{10}{3\pi}}\frac{\delta F_2 S(1-\alpha)e^{-\tau_\mathrm{SW}}}{\bar{F}+F_{LW}}\chi p_s\frac{U_{s}}{U_{so}},
\end{equation}
where $\delta F_2$ is the spherical harmonic decomposition coefficient of the quadrupole term of the incident solar radiation equal to $\frac{1}{6}\sqrt{\frac{15}{2\pi}}$. The average surface radiation, $\bar{F}$, is,
\begin{equation}
    \bar{F} = \frac{S(1-\alpha)e^{-\tau_\mathrm{SW}}}{\pi},
\end{equation}
and the downwelling surface longwave radiation derived from radiative equilibrium\cite{Robinson2012} and assumed homogeneous across the planet (the weak temperature gradient approximation), 
\begin{equation}
    F_\mathrm{LW} = \frac{S(1-\alpha)}{8}\left[1 + Dk^{-1} - (1+Dk^{-1})e^{k\tau_\mathrm{LW}}\right],
\end{equation}
where $D$ is the diffusivity factor and $k = \tau_{SW}/\tau_{LW}$. 

To account for the strength of atmospheric circulation, this model calculates the strength of surface winds using a Carnot cycle scaling\cite{Koll2016},
\begin{equation}\label{eq:wind}
    U_s = \left[\frac{R\max[(\overline{T}-T_{eq}),0]}{C_D}\frac{S(1-\alpha) e^{-\tau_\mathrm{SW}}(1-e^{-\tau_\mathrm{LW}})}{p_s}\right]^{1/3}.
\end{equation}

The average surface temperature is  $\bar{T} = ((\bar{F}+F_\mathrm{LW})/\sigma_\mathrm{SB})^{1/4}$, $R$ is the specific gas constant for the atmosphere, and $C_D$ is the surface drag coefficient. A reference wind speed for an Earth-like atmosphere is $U_{so}$ = 20.14 ms$^{-1}$. An efficiency factor, $\chi = 0.17$, was chosen to best fit the GCM results.

Finally, the thermal equilibrium time scale is determined by the thermal inertia of the atmosphere and the timescale of longwave cooling,
\begin{equation}
    \omega_o = \frac{4\sigma_\mathrm{SB}\overline{T}^3}{C_{s} + c_p p_s/g}.
\end{equation}
Where $C_s$ is the heat capacity of the surface. This analytic model allows us to explore how transitions in atmospheric state throughout Venus's history affected spin evolution by changing $q_o$ and $\omega_o$ throughout the simulation to represent different climate states. 

\subsection{Climate Evolution}
Venus transitions through three distinct climate states in this model: a steam atmosphere state, a habitable state, and its current climate state. As the goal of this work is to investigate the evolution of the habitable state, we model the steam and current climate state simplistically, as we describe below.

\subsubsection{Steam Atmosphere State}
Venus begins every simulation in a steam atmosphere state, where the residual heat of formation causes all of the water to be in vapor form in the atmosphere. The duration of this period on Venus is unknown. Estimates for Earth are around 10 Myr\cite{hamano2013emergence}, however because Venus is closer to the Sun, the steam atmosphere may have persisted for billions of years, especially if it began with a very slow rotation rate that allowed the formation of nightside cloud cover in the steam state that trapped outgoing longwave radiation\cite{turbet2021day}. However, these studies did not consider possible enhanced albedo in the steam state from hazes \cite{westall2023habitability}, and so it is still possible that a steam state on Venus may have condensed to form an ocean. We do not attempt to constrain the lifetime of the steam atmosphere state on Venus in this work. Rather, we allow for both short-lived and very long-lived steam states by terminating the steam-atmosphere state after a prescribed time, $\Delta t_s$, which ranges from 1 Myr to 4 Gyr. 

In the baseline case, the steam atmosphere has a negligible thermal tide ($q_o \approx 0$). This is motivated by the calculation of the quadrupole moment of the surface pressure bulge from GCM results of a 10-bar steam atmosphere state\cite{turbet2021day} (Equation S14). The steam atmosphere is extremely opaque to both shortwave and longwave radiation, which substantially weakens the tide\cite{salazar2024feasibility}. Additionally, modeling studies have demonstrated that the high opacity of the steam atmosphere can lead to radiative layers near the surface that suppress convection\cite{selsis2023cool,cmiel2025characterizing}. The stable stratification in the lower atmosphere collapses the strength of the thermal tide by inhibiting convection and allowing the propagation of gravity waves\cite{auclair2018atmospheric}. We relax the assumption of a negligible steam atmosphere thermal tide in our sensitivity tests and find that the strength of the thermal tide in the steam state has no effect on the maximum duration of the habitable periods (Supplementary Table 1), but it does affect the distribution of final states (with fewer tidally locked planets for stronger steam atmosphere thermal tides, Table S1). Strong thermal tides in the steam state also limit the number of planets that experience habitable periods because spin-up during the steam state leads to rapid rotation, which precludes subsequent habitable states. Therefore, a negligible tide in the steam state is a conservative assumption that maximizes the number of solutions that experience a habitable state. The exact details of the steam state, including possible tidal effects from a magma ocean \cite{farhat2025tides} and additional torques, such as the pressure torque upon the tidal bulge and pressure torque upon the pressure bulge \cite{correia2003different, musseau2024viscosity}, are thus not the focus here. These processes could alter the spin state at the onset of habitability and the resulting distribution of final spin states, but our sensitivity tests indicate that they do not affect the duration of the habitable state once established.

When $t=\Delta t_s$, we impose the end of the steam atmosphere state. At this point, Venus may enter a habitable state if its rotation rate is sufficiently slow to allow strong cloud cover.

\subsubsection{Habitable State}
For our baseline habitable case, we assume that the current N$_2$  inventory in the atmosphere (about 3\% by volume) has been constant since the outgassing of the secondary atmosphere\cite{wordsworth2016atmospheric}. Adjusting for the molecular mass of N$_2$ versus CO$_2$, this yields a surface pressure of about 2 bars\cite{pierrehumbert2010principles}. We assume a longwave optical depth $\tau_\mathrm{LW} = 1$, slightly higher than Earth's to account for enhanced absorption from pressure broadening and water vapor. We assume $\tau_\mathrm{SW} = 0.54$, which gives good agreement GCM studies \cite{leconte2015asynchronous}. We explore surface pressures between 0.5 and 4 bars with optical depths increasingly linearly with pressure as well as a 10 bar pure CO$_2$ case in our sensitivity study and find little change in the maximum duration of the habitable state (Supplementary Table 1). The albedo in the habitable state is parameterized as a function of rotation rate and incoming solar radiation.    

\paragraph{Rotation dependent albedo}
The increase in cloud cover with rotation period is the key mechanism for a long-lived habitable Venus. Therefore, we include rotation- and insolation- dependent albedo in the habitable state in our thermal tide model by interpolating GCM results \cite{yang2014strong} (Supplementary Figure 2) of an Earth-like planet with a 50-meter ocean. Albedo increases with slower rotation and increased stellar flux. 

\paragraph{Termination of habitable state}
The habitable state terminates and the planet transitions to a modern Venus atmosphere if the total absorbed shortwave radiation is above the runaway greenhouse limit\cite{kopparapu2013habitable, goldblatt2013low}, $S_{RG}$ = 300 Wm$^{-2}$. 
At every timestep in the habitable state, albedo is calculated from solar flux and rotation rate. If the resulting ASR $= S(t)\times(1-\alpha(\sigma))$ is below the runaway greenhouse limit, the planet continues in the habitable state. The habitable state terminates when the ASR crosses the runaway greenhouse limit or at 4 Gyr when we impose a mass resurfacing event. In both cases, Venus transitions to its modern climate state and remains in that state until the end of the simulation (4.6 Gyr).

\subsubsection{Modern Venus Climate State}

Strong solar heating at the sulfuric acid cloud-tops on Venus today drives a thermal tide at high altitudes and may contribute to the atmospheric super-rotation\cite{takagi2007effects}. However, as the torque due to the thermal tide is driven by column-integrated mass redistribution in the atmosphere, in the limit of hydrostatic balance, the torque is determined by surface pressure anomalies\cite{gold1969atmospheric,ingersoll1978venus}. Though the Venusian atmosphere is extremely massive, GCM studies indicate that the pressure quadrupole is weak (with $q_o$ = 200 Pa)\cite{leconte2015asynchronous}. The high opacity of the atmosphere and pervasive cloud cover means that only percent levels of solar radiation reach the surface\cite{moroz1983solar}. Additionally, the high longwave opacity minimizes temperature gradients between the day and nightside, weakening large-scale circulation and mass redistribution. For these reasons, the torque due to the thermal tide on Venus today is weaker than that of an identical planet with an Earth-like atmosphere\cite{leconte2015asynchronous}. 

We take a conservative approach by assuming the current Venusian spin state is an equilibrium position between the gravitational and thermal tides to maximize the number of solutions that end with a modern Venus spin state. We therefore tune $q_o$ in the modern Venus atmosphere state (by adjusting $\tau_{SW}$ and $\tau_{LW}$) to satisfy two criteria: i) the average surface temperature, $\bar{T} = 737$ K, and ii) that the equilibrium rotation rate is equal to -243 days (or, the other equilibria, 77 days)\cite{correia2001four}. For the baseline case with Andrade rheology, $q_o = 818$ Pa. We retune $q_o$ to ensure the correct equilibrium in the sensitivity tests involving varying $Q$ (Supplementary Table 1). However, in sensitivity tests we show that \textit{all} solutions that end with an asynchronous final rotation experience ``spin-out'' of their habitable state (Supplementary Table 1), and so our results are independent of the assumption that the modern spin state is an equilibrium. 

We also impose an instant transition to the modern Venus atmospheric state following the end of the habitable state (or at 4 Gyr when we impose a resurfacing event). In reality, the rate of CO$_2$ outgassing depends on the thermal state of the interior and the tectonic regime. As the atmospheric mass grows, the magnitude of the thermal tide would change, potentially causing dramatic spin evolution before the modern atmosphere is fully formed. Depending on the rate of atmospheric emplacement, there may not be enough time for Venus to reach its observed spin state, thus limiting the number of solutions that end with a consistent spin. Therefore, an immediate transition to a modern Venus atmosphere maximizes the number of solutions that end with a modern Venus spin state.  

\section{Data Availability}

Output from the simulations performed for this study is available on Zenodo \cite{salazar2026output}.

\section{Code Availability}

All code needed to run this model, reproduce the results reported here, and recreate all figures is available at the following public GitHub repository: \url{https://github.com/andreamsalazar/Venus_SCEM}.

\section{Acknowledgements}

A.M.S. and R.W. thank Carl Wunsch and Eli Tziperman for helpful conversations. 

\section{Funding}

A.M.S. was funded by NSF grant 2303486 from the P4CLIMATE program of the Geosciences (GEO) Directorate. R.W. acknowledges support from Leverhulme Center for Life in the
Universe grant G119167, LBAG/312. 

\section{Author contributions statement}

A.M.S. and R.W. conceived of the ideas of the manuscript. A.M.S. developed the model and conducted the experiments. A.M.S. and R.W. analyzed the results and designed the sensitivity studies. A.M.S. prepared the figures and manuscript, and R.W. provided advice and feedback on the figures, manuscript, and literature selection. Both authors reviewed the manuscript. 

\section{Competing Interests Statement}

The authors declare no competing interests.

\section{Tables}

\begin{table}[h!]
\caption{\label{tab:parameter_ranges}\textbf{Parameter ranges for spin-climate evolution model.} Dashes in the baseline case indicate random sampling in the value range, with a $^*$ indicating log-uniform sampling. Additional sensitivity tests were performed for parameters that are fixed in the baseline case.}
\begin{tabular}{@{}llll@{}}
\toprule
Parameter & Parameter Description & Value Range & Value in baseline case \\
\midrule
$\Delta t_s$ (Gyr) & Duration of steam atmosphere state & 0.001 -- 4$^*$ & -- \\
\hline
$\epsilon_o$ (deg.) & Initial obliquity & 0 -- 180 & -- \\
\hline
$\Omega_o$ (rad s$^{-1}$) & Inital rotation rate & $\frac{2\pi}{400 \mathrm{\ days}}$ -- $\frac{2\pi}{1 \mathrm{\ day}}$ & -- \\
\hline
$p_s$ (bar) & Surface pressure in habitable state & 0.5, 2, 4 & 2 \\
\hline
$\nu$ (m$^2$ s$^{-1}$) & Kinematic viscosity in core & 10$^{-4}$, 10$^{-2}$, 10 & 10$^{-2}$ \\
\hline
$S^{RG}$ (Wm$^{-2}$) & Runaway greenhouse threshold & 280, 300, 320 & 300 \\
\hline
$q_{steam}$ (Pa) & Pressure quadrupole in steam atmosphere state & 0, 500, 4000 & 0 \\
\botrule
\end{tabular}
\end{table}

\end{document}